\documentclass[aps,prd,reprint,superscriptaddress,nofootinbib,floatfix]{revtex4-2}

\usepackage{amsmath,amssymb,amsfonts}
\usepackage{graphicx}
\usepackage{bm}
\usepackage{booktabs}
\usepackage{microtype}
\usepackage[colorlinks=true,linkcolor=blue,citecolor=blue,urlcolor=blue]{hyperref}

\newcommand{\bfk}{{\bm k}_\perp}

\newcommand{\bfzero}{{\bm 0}_\perp}

\begin{document}

\title{Gravitational transverse-momentum distributions and mechanical properties of pseudoscalar mesons}

\author{Abi Jebarson A}
\email{abijebarson@gmail.com}
\affiliation{Department of Physics, Dr. B. R. Ambedkar National Institute of Technology, Jalandhar, Punjab 144008, India}

\author{Harleen Dahiya}
\email{dahiyah@nitj.ac.in}
\affiliation{Department of Physics, Dr. B. R. Ambedkar National Institute of Technology, Jalandhar, Punjab 144008, India}

% \date{\today}

\begin{abstract}
We investigate the gravitational transverse-momentum distributions and momentum-space mechanical properties of the charged pion and kaon within a relativistic light-front quark model. Combining the model-independent matching of the longitudinal and transverse energy-momentum tensor columns with on-shell constituent matching for the light-front minus sector, we determine all ten gravitational distributions and all nine light-front tensor components for $\pi^+(u)$, $K^+(u)$, and $K^+(\bar{s})$ in closed form from canonical vector distributions up to twist-4. Explicit $SU(3)$ flavor symmetry breaking and the constituent-to-hadron mass hierarchy generate a nodal boundary $a_4 = 0$ exclusively for $K^+(u)$ at large longitudinal momentum fraction $x$ and small transverse momentum $k_\perp$, while the physical light-front energy density remains strictly positive throughout phase space. In momentum space, the transverse isotropic pressure and shear stress form an azimuthally symmetric ring of positive pressure with a central depletion at $k_\perp = 0$, shifting flavor dominance from $K^+(u)$ at small $x$ to $K^+(\bar{s})$ at large $x$. Finally, the boost-invariant, wave-function-independent stress anisotropy ratio $\mathcal{R}_{T/L}$ remains strictly in the longitudinally dominated regime for $\pi^+(u)$ and $K^+(\bar{s})$, whereas $K^+(u)$ crosses the isotropic threshold $\mathcal{R}_{T/L} = 1$ at large $x$ to develop a bounded region of transverse stress dominance.
\end{abstract}

\maketitle

\section{Introduction}
\label{sec_intro}

The energy-momentum tensor (EMT) of quantum chromodynamics (QCD) is a fundamental operator governing the global and internal structure of hadrons \cite{Kobzarev:1962wt,Pagels:1966zza}. Its matrix elements provide direct access to the decomposition of hadron mass into quark, gluon, and trace anomaly contributions \cite{Ji:1994av,Ji:1995sv,Lorce:2017xzd,Yang:2018nqn,Metz:2020vxd}, as well as the partitioning of hadron angular momentum into intrinsic spin and orbital components \cite{Jaffe:1989jz,Ji:1996ek,Bakker:2004ib,Leader:2013jra,Wakamatsu:2014zza}. Beyond mass and spin, the EMT encodes the mechanical structure of hadrons, including internal pressure and shear-force distributions \cite{Polyakov:2002yz,Kumano:2017lhr,Polyakov:2018zvc,Burkert:2018bqq,Lorce:2018egm,Freese:2021czn,Burkert:2023wzr}. Understanding how these mechanical properties emerge from nonperturbative QCD dynamics is a central goal of modern hadron physics and a key pillar of the scientific program at future high-energy facilities, notably the Electron-Ion Collider (EIC) \cite{AbdulKhalek:2021gbh,AbdulKhalek:2022hcn}.

Hadron structure has traditionally been mapped through one-dimensional collinear parton distribution functions (PDFs) in deep inelastic scattering \cite{Feynman:1969ej,Bjorken:1969ja,Collins:1981uw,Jaffe:1991ra,Martin:2009iq} and electromagnetic form factors in elastic lepton-hadron scattering \cite{Hofstadter:1956qs,Perdrisat:2006hj}. Beyond one-dimensional observables, three-dimensional generalized parton distributions (GPDs) are accessed in hard exclusive processes such as deeply virtual Compton scattering and exclusive meson electroproduction \cite{Muller:1994ses,Ji:1996nm,Radyushkin:1996nd,Radyushkin:1997ki,Diehl:2000xz,Belitsky:2001ns,Diehl:2003ny,Belitsky:2005qn}, as explored extensively at HERA and Jefferson Lab \cite{CLAS:2004cri,ZEUS:2005bhf,HERMES:2007hrc,JeffersonLabHallA:2007jdm,Defurne:2017paw}. Through Fourier transforms, GPDs provide spatial imaging of partons in impact-parameter space \cite{Burkardt:2002hr,Burkardt:2002ks,Dupre:2016mai,Kumericki:2016ehc,Chen:2019lcm,Luan:2024dvc}, while their second Mellin moments connect directly to gravitational form factors (GFFs), which parameterize nonforward EMT matrix elements and encode coordinate-space distributions of energy, pressure, and shear \cite{Polyakov:2002yz,Polyakov:2018zvc,Lorce:2018egm,Freese:2021czn,Burkert:2023wzr}. Complementary to this coordinate-space picture, transverse-momentum-dependent parton distributions (TMDs) provide three-dimensional momentum-space tomography as functions of the longitudinal momentum fraction $x$ and the intrinsic transverse momentum $\bfk$ \cite{Sivers:1989cc,Mulders:1995dh,Boer:1997nt,Goeke:2005hb,Bacchetta:2006tn,Meissner:2007rx,Meissner:2008ay,Meissner:2009ww,Collins:2011ca,Diehl:2015uka,Angeles-Martinez:2015sea,Rodini:2022wki}. GPDs and GFFs characterize mechanical properties in coordinate space. The corresponding momentum-space mechanical description is governed by transverse-momentum-dependent matrix elements of the EMT \cite{Lorce:2023zzg}.

The bridge between momentum-space parton distributions and the QCD EMT was formalized through the introduction of gravitational TMDs \cite{Lorce:2023zzg}. Parameterizing the transverse-momentum-dependent forward matrix elements of the gauge-invariant canonical EMT operator yields a set of scalar distribution functions encoding partonic energy and momentum densities, momentum fluxes, and mechanical stresses. For a spin-0 target, this decomposition involves ten gravitational TMDs, all of which are naive T-even \cite{Lorce:2023zzg}. Building on this framework, recent studies have evaluated quark gravitational TMDs and momentum-space mechanical properties of the spin-$1/2$ proton in light-front models \cite{Kaur:2026wxm,Kaur:2026jjr,Saha:2026fwe}, and extended the formalism to the gluon sector \cite{Saha:2026gluon}. While the longitudinal ($\nu = +$) and transverse ($\nu = i$) columns of the momentum-space EMT match directly onto canonical vector TMDs up to twist-4 \cite{Lorce:2023zzg}, the light-front minus column ($\nu = -$) involves the unintegrated quark light-front energy $k^-$. Within the on-shell constituent approach~\cite{Jebarson:2026onshell}, this sector closes algebraically, determining all ten gravitational TMDs in terms of canonical vector TMDs.

As the pseudo-Goldstone bosons of dynamical chiral symmetry breaking \cite{Nambu:1961tp,Pich:1995bw}, the pion ($\pi^+$) and kaon ($K^+$) serve as clean benchmarks for testing nonperturbative QCD and emergent hadron mass, as highlighted by recent studies using basis light-front quantization, Dyson-Schwinger equations, and lattice QCD \cite{Lan:2019rba,Roberts:2021nhw,Raya:2021zrz,Ding:2024saz,Chang:2025lrc}. Moreover, contrasting the symmetric light valence structure of the pion ($u\bar{d}$) with the pronounced quark mass hierarchy of the kaon ($u\bar{s}$) provides an optimal setting to isolate $SU(3)$ flavor symmetry breaking in momentum space. In this work, we perform a comparative study of the pion and kaon within light-front dynamics \cite{RevModPhys.21.392,Brodsky:1997de}, employing the relativistic light-front quark model (LFQM) based on the Brodsky-Huang-Lepage (BHL) prescription \cite{Lepage:1980fj,Brodsky:1982nx,Xiao:2003wf,Qian:2008px}. We investigate how quark mass asymmetry shapes the canonical vector TMDs, the full set of gravitational TMDs, and the resulting momentum-space mechanical properties, including transverse pressure distributions, shear stress, and transverse-to-longitudinal stress anisotropy.

This paper is organized as follows. In Sec.~\ref{sec_methodology}, we outline the tensor parameterization of the TMD EMT for spin-0 mesons, specify the LFQM wave functions, and define the momentum-space mechanical observables. In Sec.~\ref{sec_results}, we present and discuss our results for the vector TMDs, gravitational TMDs, light-front EMT distributions, transverse pressure rings, and stress anisotropy. Throughout these subsections, we systematically compare the pion and kaon in detail. . We summarize our results in Sec.~\ref{sec_conclusion}.

\section{Theoretical Framework and Methodology}
\label{sec_methodology}
\subsection{Light-front energy-momentum tensor and gravitational TMDs for spin-0 mesons}
\label{subsec_emt_spin0}

We adopt light-front coordinates where an arbitrary four-vector $a^\mu$ is represented by $a^\mu = [a^+, a^-, {\bm a}_\perp]$, with $a^\pm = (a^0 \pm a^3)/\sqrt{2}$ and transverse vector ${\bm a}_\perp = (a^1, a^2)$ \cite{RevModPhys.21.392,Brodsky:1997de}. The nonvanishing metric components are $g^{+-} = g^{-+} = 1$ and $g^{ij} = -\delta^{ij}$ for $i,j \in \{1,2\}$, giving the scalar product $a \cdot b = a^+ b^- + a^- b^+ - {\bm a}_\perp \cdot {\bm b}_\perp$. For a hadron of mass $M$ with four-momentum $P^\mu = [P^+, P^-, \bfzero]$ where $P^- = M^2/(2P^+)$, we introduce the lightlike auxiliary vector $N^\mu = [0, M^2/P^+, \bfzero]$ satisfying $N^2 = 0$ and $P \cdot N = M^2$, together with the transverse projector $g_T^{\mu\nu} = g^{\mu\nu} - (P^\mu N^\nu + P^\nu N^\mu)/M^2 + N^\mu N^\nu/M^2$. Any four-vector can then be expanded in the basis $\{P^\mu, N^\mu, a_T^\mu\}$ as
\begin{equation}
    a^\mu = \frac{a^+}{P^+}\left( P^\mu - \frac{1}{2}N^\mu \right) + \frac{a^- P^+}{M^2} N^\mu + a_T^\mu,
    \label{eq_vector_decomp}
\end{equation}
where $a_T^\mu = [0, 0, {\bm a}_\perp]$.

The local gauge-invariant canonical quark EMT operator is defined by \cite{Leader:2013jra,Lorce:2015lna,Lorce:2023zzg}
\begin{equation}
    T_{q,\text{gic}}^{\mu\nu}(z) = \bar{\psi}(z) \gamma^\mu \frac{i}{2} \overleftrightarrow{D}_{\text{pure}}^\nu \psi(z),
    \label{eq_emt_operator}
\end{equation}
where $\overleftrightarrow{D}_{\text{pure}}^\nu = \overrightarrow{D}_{\text{pure}}^\nu - \overleftarrow{D}_{\text{pure}}^\nu$, and $D_{\text{pure}}^\nu$ denotes the pure-gauge covariant derivative associated with a future- or past-pointing Wilson line. In the light-front gauge $A^+ = 0$ with appropriate boundary conditions, the Wilson line reduces to unity and $D_{\text{pure}}^\nu$ reduces to the ordinary partial derivative $\partial^\nu$.

To access the momentum-space structure of this operator in a spin-0 meson state, we define the bilocal TMD EMT correlator $\mathcal{T}_q^{\mu\nu}(P, x, \bfk)$ as \cite{Lorce:2023zzg}
\begin{equation}
\begin{aligned}
    &\mathcal{T}_q^{\mu\nu}(P, x, \bfk) = \frac{1}{2} \int \frac{dz^- d^2{\bm z}_\perp}{(2\pi)^3} e^{i(x P^+ z^- - \bfk \cdot {\bm z}_\perp)} \\
    &\quad \times i\partial_z^\nu \langle P | \bar{\psi}\bigl(-\tfrac{z}{2}\bigr) \gamma^\mu \mathcal{W}\bigl(-\tfrac{z}{2}, \tfrac{z}{2}\bigr) \psi\bigl(\tfrac{z}{2}\bigr) | P \rangle \Big|_{z^+=0},
\end{aligned}
\label{eq_tmd_emt_correlator}
\end{equation}
where $\mathcal{W}\bigl(-\tfrac{z}{2}, \tfrac{z}{2}\bigr)$ is the staple-shaped gauge link ensuring color gauge invariance. For a spin-0 target, Lorentz covariance, parity, and Hermiticity allow $\mathcal{T}_q^{\mu\nu}$ to be parameterized in terms of ten scalar gravitational TMDs $a_j(x, \bfk^2)$ ($j=0, \dots, 9$),
\begin{equation}
    \begin{aligned}
        \mathcal{T}_q^{\mu\nu} = \frac{1}{P^+} \Big\{ & P^\mu P^\nu a_1 + N^\mu N^\nu a_2 + k_T^\mu k_T^\nu a_3 + P^\mu N^\nu a_4 \\
        & + N^\mu P^\nu a_5 + P^\mu k_T^\nu a_6 + k_T^\mu P^\nu a_7 + N^\mu k_T^\nu a_8 \\
        & + k_T^\mu N^\nu a_9 + M^2 g_T^{\mu\nu} a_0 \Big\},
        \label{eq_emt_param}
    \end{aligned}
\end{equation}
where $k_T^\mu = [0, 0, \bfk]$ with $k_T^2 = -\bfk^2$. Because spin-0 hadrons carry no polarization degrees of freedom, all ten functions $a_j$ are naive T-even and survive in the absence of initial- or final-state interactions \cite{Lorce:2023zzg}.

The corresponding quark vector TMD correlator $\Phi^{[\gamma^\mu]}$ for a spin-0 target is parameterized up to twist-4 by three canonical vector TMDs \cite{Bacchetta:2006tn,Meissner:2008ay,Rodini:2022wki},
\begin{equation}
    \begin{aligned}
        \Phi^{[\gamma^+]} & = f_1(x, \bfk^2), \\
        \Phi^{[\gamma_T^i]} & = \frac{k_T^i}{P^+} f^\perp(x, \bfk^2), \\
        \Phi^{[\gamma^-]} & = \left(\frac{M}{P^+}\right)^2 f_3(x, \bfk^2),
        \label{eq_vector_tmds}
    \end{aligned}
\end{equation}
where $f_1$ is twist-2, $f^\perp$ is twist-3, and $f_3$ is twist-4. Reconstructing the full four-vector correlator yields
\begin{equation}
    \Phi^{[\gamma^\mu]} = \frac{1}{P^+} \left[ P^\mu f_1 + k_T^\mu f^\perp + N^\mu \left( f_3 - \frac{1}{2} f_1 \right) \right].
    \label{eq_phi_reconstruct}
\end{equation}

For the longitudinal ($\nu = +$) and transverse ($\nu = i$) components, integration by parts in Eq.~\eqref{eq_tmd_emt_correlator} directly pulls out the quark momentum components $k^+ = x P^+$ and $k_T^i$, yielding $\mathcal{T}_q^{\mu\nu} = \Phi^{[\gamma^\mu]} k^\nu$. Matching this form onto Eq.~\eqref{eq_emt_param} establishes the model-independent relations \cite{Lorce:2023zzg}
\begin{equation}
    \begin{aligned}
        a_1 &= x f_1, \qquad & a_6 &= f_1, \\
        a_3 &= f^\perp, \qquad & a_7 &= x f^\perp, \\
        a_5 &= x \left( f_3 - \frac{1}{2} f_1 \right), \qquad & a_8 &= f_3 - \frac{1}{2} f_1, \\
        a_0 &= 0.
        \label{eq_matching_plus_perp}
    \end{aligned}
\end{equation}
Equation~\eqref{eq_matching_plus_perp} determines seven of the ten gravitational TMDs directly in terms of the canonical vector TMD triplet $\{f_1, f^\perp, f_3\}$.
\subsection{On-shell constituent matching for the light-front minus sector}
\label{subsec_onshell}

The remaining three gravitational TMDs, $a_2$, $a_4$, and $a_9$, govern the light-front minus column ($\nu = -$) of the EMT correlator, where the quark light-front energy $k^-$ remains inside the correlator integral \cite{Lorce:2023zzg}. Following the on-shell constituent approach~\cite{Jebarson:2026onshell}, we treat the active quark on its effective mass shell, $k^2 = m_q^2$, which fixes its light-front energy algebraically as
\begin{equation}
    k^- = \frac{m_q^2 + \bfk^2}{2 x P^+}.
    \label{eq_kminus_onshell}
\end{equation}
Expanding the quark four-momentum $k^\mu$ via Eq.~\eqref{eq_vector_decomp} yields $k^\mu = x P^\mu + k_T^\mu + \mathcal{K}(x, \bfk^2) N^\mu$, with the kinematic function
\begin{equation}
    \mathcal{K}(x, \bfk^2) \equiv \frac{m_q^2 + \bfk^2}{2 x M^2} - \frac{x}{2}.
    \label{eq_K_def}
\end{equation}

This on-shell condition factorizes $k^-$ out of the correlator, extending $\mathcal{T}_q^{\mu\nu} = \Phi^{[\gamma^\mu]} k^\nu$ to all tensor components. Projecting this correlator expansion onto Eq.~\eqref{eq_emt_param} determines the remaining three gravitational TMDs,
\begin{equation}
\begin{aligned}
    a_4 &= \mathcal{K} f_1, \\
    a_9 &= \mathcal{K} f^\perp, \\
    a_2 &= \mathcal{K} \left( f_3 - \frac{1}{2} f_1 \right).
\end{aligned}
\label{eq_matching_minus}
\end{equation}
The complete set of light-front EMT components $\mathcal{T}_q^{\mu\nu}$ is then given explicitly by
\begin{subequations}
\label{eq_all_T_components}
\begin{align}
    \mathcal{T}_q^{++} &= x P^+ f_1, \label{eq_T_pp} \\
    \mathcal{T}_q^{+i} &= k_T^i f_1, \label{eq_T_pi} \\
    \mathcal{T}_q^{+-} &= \frac{m_q^2 + \bfk^2}{2 x P^+} f_1, \label{eq_T_pm} \\
    \mathcal{T}_q^{i+} &= x k_T^i f^\perp, \label{eq_T_ip} \\
    \mathcal{T}_q^{ij} &= \frac{k_T^i k_T^j}{P^+} f^\perp, \label{eq_T_ij} \\
    \mathcal{T}_q^{i-} &= \frac{m_q^2 + \bfk^2}{2 x (P^+)^2} k_T^i f^\perp, \label{eq_T_im} \\
    \mathcal{T}_q^{-+} &= x \frac{M^2}{P^+} f_3, \label{eq_T_mp} \\
    \mathcal{T}_q^{-i} &= \frac{M^2}{(P^+)^2} k_T^i f_3, \label{eq_T_mi} \\
    \mathcal{T}_q^{--} &= \frac{M^2 (m_q^2 + \bfk^2)}{2 x (P^+)^3} f_3. \label{eq_T_mm}
\end{align}
\end{subequations}
Formal details of this on-shell constituent matching are presented in Ref.~\cite{Jebarson:2026onshell}.

\subsection{Light-front quark model for pseudoscalar mesons}
\label{subsec_lfqm}

We evaluate the canonical vector TMDs within the relativistic LFQM for pseudoscalar mesons \cite{Lepage:1980fj,Brodsky:1982nx,Xiao:2003wf,Qian:2008px,Kaur:2020vkq,Kaur:2020par,A:2025sgk}. The valence quark-antiquark Fock state of a pseudoscalar meson $|M(P)\rangle$ with total momentum $P$ is expanded as
\begin{equation}
\begin{aligned}
    |M(P)\rangle & = \sum_{\lambda_1, \lambda_2} \int  \frac{dx\, d^2\bfk}{16\pi^3 \sqrt{x(1-x)}} \Psi(x, \bfk, \lambda_1, \lambda_2) \\
    & \times |x P^+, \bfk, \lambda_1; (1-x) P^+, -\bfk, \lambda_2\rangle,
\end{aligned}
\label{eq_fock_state}
\end{equation}
where $x$ and $\bfk$ denote the longitudinal momentum fraction and relative transverse momentum of the active quark, and $\lambda_1, \lambda_2$ are the constituent helicities. The two-body light-front wave function factorizes into a spin-orbit part and a momentum-space wave function as
\begin{equation}
    \Psi(x, \bfk, \lambda_1, \lambda_2) = \chi^M(x, \bfk, \lambda_1, \lambda_2) \varphi^M(x, \bfk).
    \label{eq_wavefunction_split}
\end{equation}

The momentum-space wave function is parameterized via the BHL prescription \cite{Lepage:1980fj,Brodsky:1982nx,Kaur:2020vkq,Luan:2024dvc},
\begin{equation}
    \varphi^M(x, \bfk) = A_M \exp\left[ -\frac{\mathcal{M}^2}{8\beta_M^2} - \frac{(m_q^2 - m_{\bar{q}}^2)^2}{8\beta_M^2 \mathcal{M}^2} \right],
    \label{eq_bhl_wavefunction}
\end{equation}
where $A_M$ is the normalization constant, $\beta_M$ is the harmonic scale parameter, and the invariant mass squared of the noninteracting quark-antiquark system is
\begin{equation}
    \mathcal{M}^2 = \frac{m_q^2 + \bfk^2}{x} + \frac{m_{\bar{q}}^2 + \bfk^2}{1-x}.
    \label{eq_invariant_mass}
\end{equation}
The front-form spin wave function $\chi^M(x, \bfk, \lambda_1, \lambda_2)$ is obtained from the instant-form spin state through a Melosh-Wigner rotation \cite{Qian:2008px,Xiao:2003wf},
\begin{equation}
    \chi^M(x, \bfk, \lambda_1, \lambda_2) = \frac{\bar{u}(k_1, \lambda_1) \gamma_5 v(k_2, \lambda_2)}{\sqrt{2 [\mathcal{M}^2 - (m_q - m_{\bar{q}})^2]}},
    \label{eq_spin_wavefunction}
\end{equation}
where $k_1$ and $k_2$ denote the four-momenta of the active quark and spectator antiquark, respectively.

In the valence Fock-state overlap representation, the quark vector TMD correlator $\Phi^{[\gamma^\mu]}(x, \bfk)$ at tree level takes the form
\begin{equation}
\begin{aligned}
    \Phi^{[\gamma^\mu]}(x, \bfk) & = \frac{1}{16\pi^3 (2 x P^+)} \sum_{\lambda_1', \lambda_1, \lambda_2} \Psi^*(x, \bfk, \lambda_1', \lambda_2) \\
    & \times \bar{u}(k_1, \lambda_1') \gamma^\mu u(k_1, \lambda_1) \Psi(x, \bfk, \lambda_1, \lambda_2).
\end{aligned}
\label{eq_vector_overlap}
\end{equation}
Evaluating the on-shell Dirac bilinears $\bar{u}(k_1, \lambda_1') \gamma^\mu u(k_1, \lambda_1) = 2 k_1^\mu \delta_{\lambda_1' \lambda_1}$ with $k_1^+ = x P^+$, ${\bm k}_{1\perp} = \bfk$, and $k_1^- = (m_q^2 + \bfk^2)/(2 x P^+)$, and matching onto Eq.~\eqref{eq_vector_tmds}, yields the general light-front wave function overlap expressions for the canonical vector TMDs,
\begin{equation}
\begin{aligned}
    f_1(x, \bfk^2) &= \frac{1}{16\pi^3} \sum_{\lambda_1, \lambda_2} |\Psi_{\lambda_1\lambda_2}|^2, \\
    f^\perp(x, \bfk^2) &= \frac{1}{16\pi^3 x} \sum_{\lambda_1, \lambda_2} |\Psi_{\lambda_1\lambda_2}|^2, \\
    f_3(x, \bfk^2) &= \frac{m_q^2 + \bfk^2}{32\pi^3 x^2 M^2} \sum_{\lambda_1, \lambda_2} |\Psi_{\lambda_1\lambda_2}|^2,
\end{aligned}
\label{eq_lfqm_vector_tmds}
\end{equation}
where $\Psi_{\lambda_1 \lambda_2} \equiv \Psi(x, \bfk, \lambda_1, \lambda_2)$ with $\lambda_{1,2} \in \{\uparrow, \downarrow\}$ and $\sum_{\lambda_1, \lambda_2} |\Psi_{\lambda_1 \lambda_2}|^2 = |\Psi_{\uparrow\uparrow}|^2 + |\Psi_{\uparrow\downarrow}|^2 + |\Psi_{\downarrow\uparrow}|^2 + |\Psi_{\downarrow\downarrow}|^2$.

For the present calculations, we adopt standard constituent quark masses and harmonic scale parameters from Refs.~\cite{Xiao:2003wf,Qian:2008px,Luan:2024dvc}, given by $m_u = m_d = 0.200\text{ GeV}$, $m_s = 0.556\text{ GeV}$, $\beta_\pi = 0.410\text{ GeV}$, and $\beta_K = 0.405\text{ GeV}$, together with the physical meson masses $M_\pi = 0.140\text{ GeV}$ and $M_K = 0.494\text{ GeV}$. The normalization constants $A_M$ are fixed by the valence quark number sum rule $\int_0^1 dx \int d^2\bfk\, f_1(x, \bfk^2) = 1$.

\subsection{Momentum-space mechanical properties and stress anisotropy}
\label{subsec_mechanics}

The components of the light-front EMT $\mathcal{T}_q^{\mu\nu}$ encode the mechanical properties of hadrons in three-dimensional momentum space \cite{Lorce:2023zzg,Jebarson:2026onshell,Kaur:2026wxm,Kaur:2026jjr,Saha:2026fwe,Saha:2026gluon}. The component $\mathcal{T}_q^{++}$ in Eq.~\eqref{eq_T_pp} represents the longitudinal momentum density carried by the active quark. Meanwhile, the off-diagonal transverse-longitudinal components govern momentum flow and transport, $\mathcal{T}_q^{+i}$ in Eq.~\eqref{eq_T_pi} describes the azimuthally symmetric radial transverse momentum density, whereas $\mathcal{T}_q^{i+}$ in Eq.~\eqref{eq_T_ip} represents the transverse flux of longitudinal inertia.

The ratio of the inertia flux to the longitudinal momentum density defines the local convective transport velocity of the active quark \cite{Lorce:2023zzg,Jebarson:2026onshell},
\begin{equation}
    v_\perp^i(x, \bfk) \equiv \frac{\mathcal{T}_q^{i+}}{\mathcal{T}_q^{++}} = \frac{f^\perp(x, \bfk^2)}{P^+ f_1(x, \bfk^2)} k_T^i = \frac{k_T^i}{x P^+}.
    \label{eq_convective_velocity}
\end{equation}
In the on-shell constituent framework, the corresponding energy flux velocity $v_{E,\perp}^i \equiv \mathcal{T}_q^{i-} / \mathcal{T}_q^{+-}$ identically satisfies $v_{E,\perp}^i = v_\perp^i$, demonstrating local convective equivalence between energy and momentum transport in momentum space \cite{Jebarson:2026onshell}.

The spatial components $\mathcal{T}_q^{ij}$ in Eq.~\eqref{eq_T_ij} form the internal transverse stress tensor. Decomposing $\mathcal{T}_q^{ij} = \delta^{ij} \sigma_q + (\hat{k}_T^i \hat{k}_T^j - \frac{1}{2}\delta^{ij}) \Pi_q$ into trace and traceless parts yields the transverse isotropic pressure $\sigma_q$ and shear stress $\Pi_q$ \cite{Polyakov:2018zvc,Lorce:2023zzg},
\begin{equation}
\begin{aligned}
    \sigma_q(x, \bfk^2) &= \frac{1}{2} \Pi_q(x, \bfk^2) \\
    &= -\frac{1}{2 P^+} k_T^2 f^\perp(x, \bfk^2) = \frac{\bfk^2}{2 P^+} f^\perp(x, \bfk^2).
\end{aligned}
\label{eq_transverse_pressure}
\end{equation}
Since spin-0 targets carry no polarization, antisymmetric and spin-dependent stress components vanish identically. The explicit $\bfk^2$ prefactor in Eq.~\eqref{eq_transverse_pressure} ensures that the transverse pressure vanishes at $\bfk = \bfzero$, producing a characteristic ring structure in the transverse momentum plane.

To quantify the longitudinal normal stress via the rescaled minus-minus component $(P^+/M)^2 \mathcal{T}_q^{--}$ from Eq.~\eqref{eq_T_mm}, we define the boost-invariant transverse-to-longitudinal stress anisotropy ratio $\mathcal{R}_{T/L} \equiv \mathcal{R}_{L/T}^{-1}$, the reciprocal of the longitudinal-to-transverse ratio introduced in Ref.~\cite{Jebarson:2026onshell},
\begin{equation}
\begin{aligned}
    \mathcal{R}_{T/L}(x, \bfk^2) &\equiv \frac{\sigma_q(x, \bfk^2)}{(P^+/M)^2 \mathcal{T}_q^{--}(x, \bfk^2)} \\
    &= \frac{x \bfk^2 f^\perp(x, \bfk^2)}{(m_q^2 + \bfk^2) f_3(x, \bfk^2)}.
\end{aligned}
\label{eq_RTL_def}
\end{equation}
Applying the relations from Eq.~\eqref{eq_lfqm_vector_tmds} simplifies Eq.~\eqref{eq_RTL_def} to
\begin{equation}
    \mathcal{R}_{T/L}(x, \bfk^2) = \frac{2 x^2 M^2 \bfk^2}{(m_q^2 + \bfk^2)^2}.
    \label{eq_RTL_analytic}
\end{equation}
The ratio $\mathcal{R}_{T/L}$ characterizes the local mechanical state in momentum space, where $\mathcal{R}_{T/L} < 1$ corresponds to a regime dominated by longitudinal normal stress, $\mathcal{R}_{T/L} = 1$ marks the isotropic boundary where transverse and longitudinal stresses balance, and $\mathcal{R}_{T/L} > 1$ identifies a transversely dominated stress regime.

\section{Results and Discussion}
\label{sec_results}

In this section, we present numerical results for three valence constituent states, namely the $u$ quark in $\pi^+$, the $u$ quark in $K^+$, and the $\bar{s}$ antiquark in $K^+$. All numerical computations are carried out at $P^+ = 1.0\text{ GeV}$, while every plotted distribution, scaled EMT component, and integrated observable presented below is constructed as a boost-invariant quantity independent of $P^+$. Here $k_\perp \equiv |\bfk|$ denotes the transverse momentum magnitude.

\subsection{Canonical vector TMDs}
\label{subsec_results_vector_tmds}

\begin{figure*}[t]
    \centering
    \includegraphics[width=\textwidth]{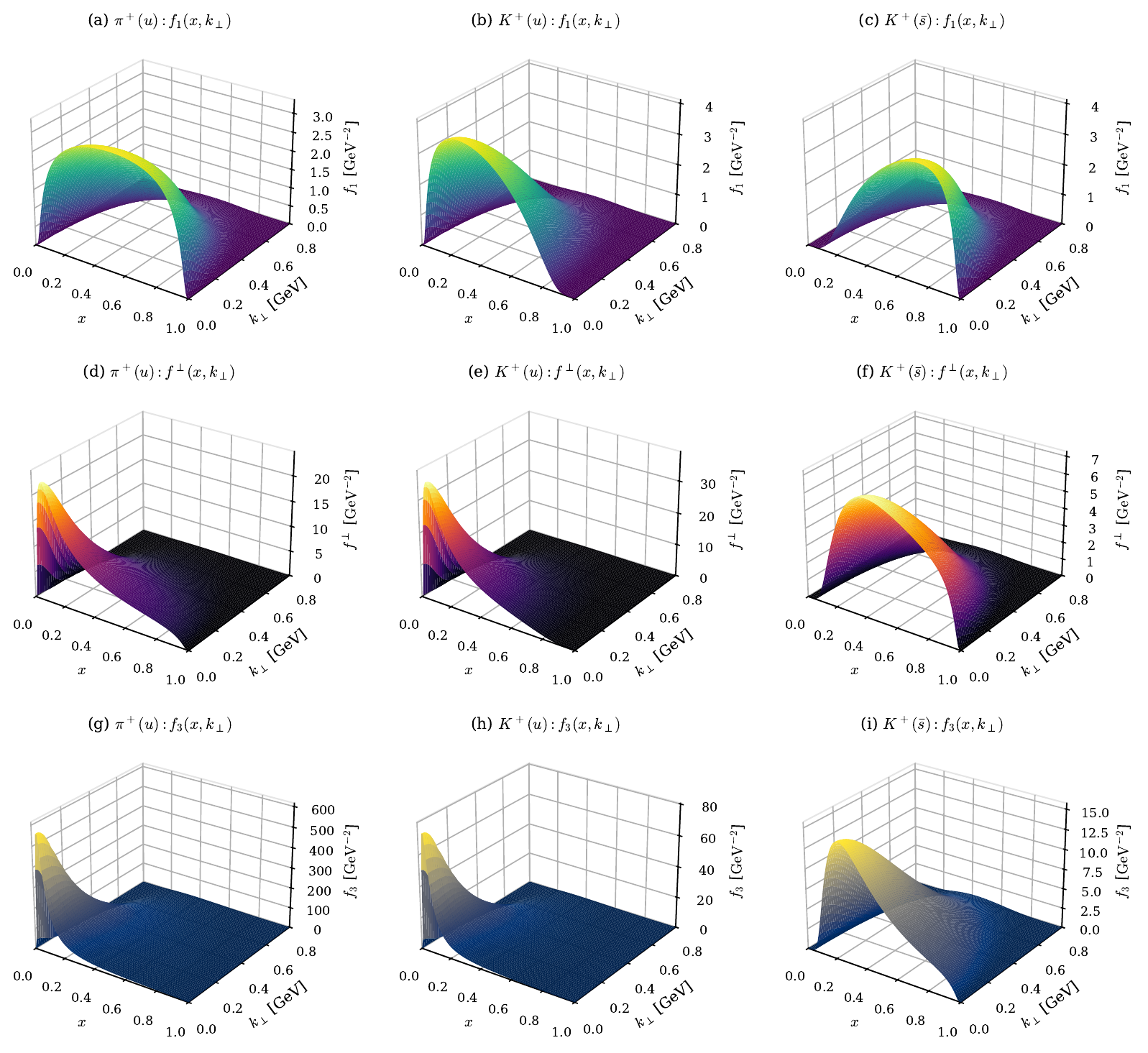}
    \caption{Three-dimensional surface profiles of the canonical vector TMDs. The left, middle, and right columns correspond to $\pi^+(u)$, $K^+(u)$, and $K^+(\bar{s})$, respectively, while the top, middle, and bottom rows display the twist-2 distribution $f_1$, the twist-3 distribution $f^\perp$, and the twist-4 distribution $f_3$.}
    \label{fig_vector_tmd_surfaces}
\end{figure*}

In Eq.~\eqref{eq_vector_tmds}, the vector TMD correlator of a spin-0 meson is completely specified up to twist-4 by three independent unpolarized functions, $f_1$, $f^\perp$, and $f_3$. Because all ten gravitational TMDs and all nine light-front EMT components reduce analytically to combinations of this triplet in Eqs.~\eqref{eq_matching_plus_perp} and \eqref{eq_matching_minus}, we begin by examining $\{f_1, f^\perp, f_3\}$ across the three constituent states in Fig.~\ref{fig_vector_tmd_surfaces}.

In the top row of Fig.~\ref{fig_vector_tmd_surfaces}, the leading-twist unpolarized distribution $f_1(x, k_\perp)$ directly reflects constituent quark mass symmetry versus asymmetry. For the pion with equal quark masses $m_u = m_d$, the distribution is symmetric about $x = 0.50$, peaking at $f_1 \approx 3.11\text{ GeV}^{-2}$ at $k_\perp = 0$. For the kaon, the mass hierarchy between the light $u$ quark and the heavier $\bar{s}$ antiquark breaks this symmetry. Because $\varphi^M$ and the spin-summed overlap are invariant under the simultaneous exchange $(x, m_q) \leftrightarrow (1-x, m_{\bar{q}})$, the kaon distributions obey $f_1^{K^+(u)}(x, k_\perp) = f_1^{K^+(\bar{s})}(1-x, k_\perp)$ and share the same peak amplitude of $3.81\text{ GeV}^{-2}$ at $k_\perp = 0$. The $K^+(u)$ peak shifts to $x \approx 0.26$, while the $K^+(\bar{s})$ peak shifts symmetrically to $x \approx 0.74$, reflecting the larger longitudinal momentum fraction carried by the heavier strange constituent in the BHL LFQM.

In the middle row of Fig.~\ref{fig_vector_tmd_surfaces}, the twist-3 distribution $f^\perp(x, k_\perp)$ shifts toward smaller $x$ relative to $f_1$ due to the $1/x$ kinematic weight in its light-front overlap in Eq.~\eqref{eq_lfqm_vector_tmds}, while still vanishing as $x \to 0$ from the exponential suppression of the BHL wave function. Because the light-$u$ distribution in $K^+$ is already concentrated at low $x$, this small-$x$ enhancement is strongest for the light constituents, reaching $36.1\text{ GeV}^{-2}$ for $K^+(u)$ and $22.9\text{ GeV}^{-2}$ for $\pi^+(u)$ at $x \approx 0.06$. By contrast, $K^+(\bar{s})$ reaches $6.7\text{ GeV}^{-2}$ at $x \approx 0.40$, since the heavy strange constituent remains localized at larger $x$.

In the bottom row of Fig.~\ref{fig_vector_tmd_surfaces}, the twist-4 distribution $f_3(x, k_\perp)$ is likewise boost invariant and reflects two competing kinematic features of its light-front overlap in Eq.~\eqref{eq_lfqm_vector_tmds}. Although the $1/(x^2 M^2)$ prefactor amplifies the small-$x$ region, $f_3$ still vanishes exponentially as $x \to 0$ because the BHL Gaussian factor overwhelms any power-law enhancement. Consequently, $f_3$ reaches finite maxima at $k_\perp = 0$, yielding small-$x$ peaks at $x \approx 0.029$ of $579.0\text{ GeV}^{-2}$ for $\pi^+(u)$, amplified by the small pion mass $M_\pi$, and $75.9\text{ GeV}^{-2}$ for $K^+(u)$. Meanwhile, the $(m_q^2 + k_\perp^2)$ numerator broadens the transverse-momentum profile and produces a peak of $14.6\text{ GeV}^{-2}$ at $x \approx 0.23$ for $K^+(\bar{s})$.

\subsection{Gravitational TMDs and nodal boundary structure}
\label{subsec_results_gravtmds}

\begin{figure*}[t]
    \centering
    \includegraphics[width=\textwidth]{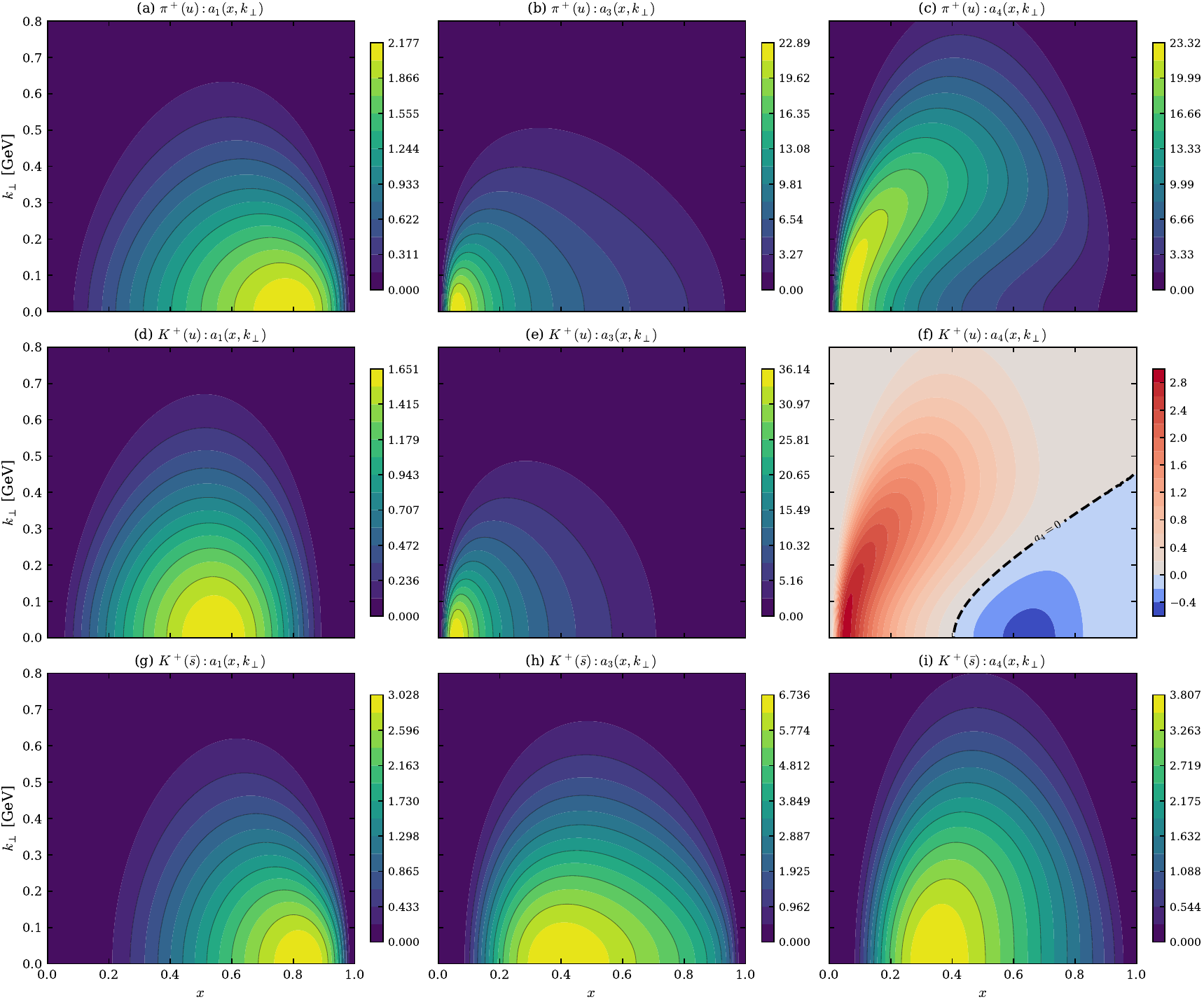}
    \caption{Two-dimensional contour distributions of the primary gravitational TMDs $a_1(x, k_\perp)$, $a_3(x, k_\perp)$, and $a_4(x, k_\perp)$ in the left, middle, and right columns, respectively. The top, middle, and bottom rows correspond to $\pi^+(u)$, $K^+(u)$, and $K^+(\bar{s})$, respectively, and the black dashed contour in panel (f) indicates the nodal line $a_4 = 0$ where the kinematic factor $\mathcal{K}(x, k_\perp^2)$ changes sign.}
    \label{fig_gravtmds_condensed}
\end{figure*}

Among the ten gravitational TMDs in Eq.~\eqref{eq_emt_param}, $a_0$ vanishes identically, $a_6 = f_1$ appears in Fig.~\ref{fig_vector_tmd_surfaces}, and $a_7$ and $a_9$ are direct $x$- and $\mathcal{K}$-weighted multiples of $a_3$ via Eqs.~\eqref{eq_matching_plus_perp} and \eqref{eq_matching_minus}. Meanwhile, $\{a_2, a_5, a_8\}$ share the twist-4 combination $(f_3 - \frac{1}{2}f_1)$ that enters the minus-row EMT densities in Sec.~\ref{subsec_results_emt_partition}. Figure~\ref{fig_gravtmds_condensed} therefore focuses on the three representative gravitational TMDs $\{a_1, a_3, a_4\}$ spanning the longitudinal, transverse, and on-shell minus sectors: $a_1$ governs $\mathcal{T}_q^{++}/P^+$, $a_3$ generates $\mathcal{T}_q^{ij}$ and $\sigma_q$, and $a_4$ enters the light-front energy density via $\mathcal{T}_q^{+-} = (M^2/P^+)(\frac{1}{2}a_1 + a_4)$.

In the left column of Fig.~\ref{fig_gravtmds_condensed}, $a_1(x, k_\perp)$ peaks at $x \approx 0.79$ with amplitude $2.18\text{ GeV}^{-2}$ for $\pi^+(u)$, at $x \approx 0.55$ with $1.65\text{ GeV}^{-2}$ for $K^+(u)$, and at $x \approx 0.83$ with $3.03\text{ GeV}^{-2}$ for $K^+(\bar{s})$. In the middle column, $a_3(x, k_\perp)$ concentrates its strength in the low-$x$ region for $\pi^+(u)$ and $K^+(u)$ while remaining centered at intermediate $x$ for $K^+(\bar{s})$, directly mapping the twist-3 input that drives the transverse stress tensor.

In the right column, $a_4(x, k_\perp)$ exhibits a qualitative feature arising from the kinematic factor $\mathcal{K}(x, \bfk^2)$ in Eq.~\eqref{eq_K_def}. For the pion, since $m_u > M_\pi$, the mass-dependent first term exceeds $x/2$ throughout $x \in (0, 1]$, keeping $\mathcal{K}(x, \bfk^2) > 0$ everywhere for $\pi^+(u)$ and $a_4$ strictly positive with a peak of $23.3\text{ GeV}^{-2}$ at $x \approx 0.06$. Similarly, for $K^+(\bar{s})$, $m_s > M_K$ keeps $\mathcal{K}(x, \bfk^2) > 0$ across the full kinematic domain, reaching a peak of $3.81\text{ GeV}^{-2}$ at $x \approx 0.35$.

In contrast, for the $u$ quark in $K^+$, the constituent mass $m_u$ is smaller than the kaon mass $M_K$. At large $x$ and small $k_\perp$, the $-x/2$ term in Eq.~\eqref{eq_K_def} overtakes the first term and drives $\mathcal{K}(x, \bfk^2)$ negative. Setting $\mathcal{K}(x, \bfk^2) = 0$ defines the nodal curve in the $(x, k_\perp)$ plane,
\begin{equation}
    k_\perp^{\text{node}}(x) = \sqrt{x^2 M_K^2 - m_u^2}.
    \label{eq_nodal_line}
\end{equation}
Since Eq.~\eqref{eq_nodal_line} yields a real transverse momentum only for $x \ge m_u / M_K \approx 0.405$, the factor $\mathcal{K}(x, k_\perp^2)$ remains strictly positive for all $k_\perp$ when $x < 0.405$. For $x > 0.405$, $\mathcal{K}$ becomes negative below $k_\perp^{\text{node}}(x)$ and crosses zero along the nodal boundary in Fig.~\ref{fig_gravtmds_condensed}(f). Inside this region, $a_4$ drops to a minimum of $-0.46\text{ GeV}^{-2}$ at $x \approx 0.65$, compared with its small-$x$ maximum of $2.91\text{ GeV}^{-2}$ at $x \approx 0.05$. However, the physical light-front energy density $\mathcal{T}_q^{+-} = (M^2/P^+)(\frac{1}{2}a_1 + a_4)$ remains strictly positive even where $a_4 < 0$, because the $-x/2$ term cancels against $\frac{1}{2}a_1$. This nodal boundary in $a_4$ is thus a signature of $SU(3)$ flavor symmetry breaking and the constituent-to-hadron mass hierarchy $m_q / M$.

\subsection{Light-front energy-momentum tensor partition and integrated moments}
\label{subsec_results_emt_partition}

\begin{figure*}[t]
    \centering
    \includegraphics[width=\textwidth]{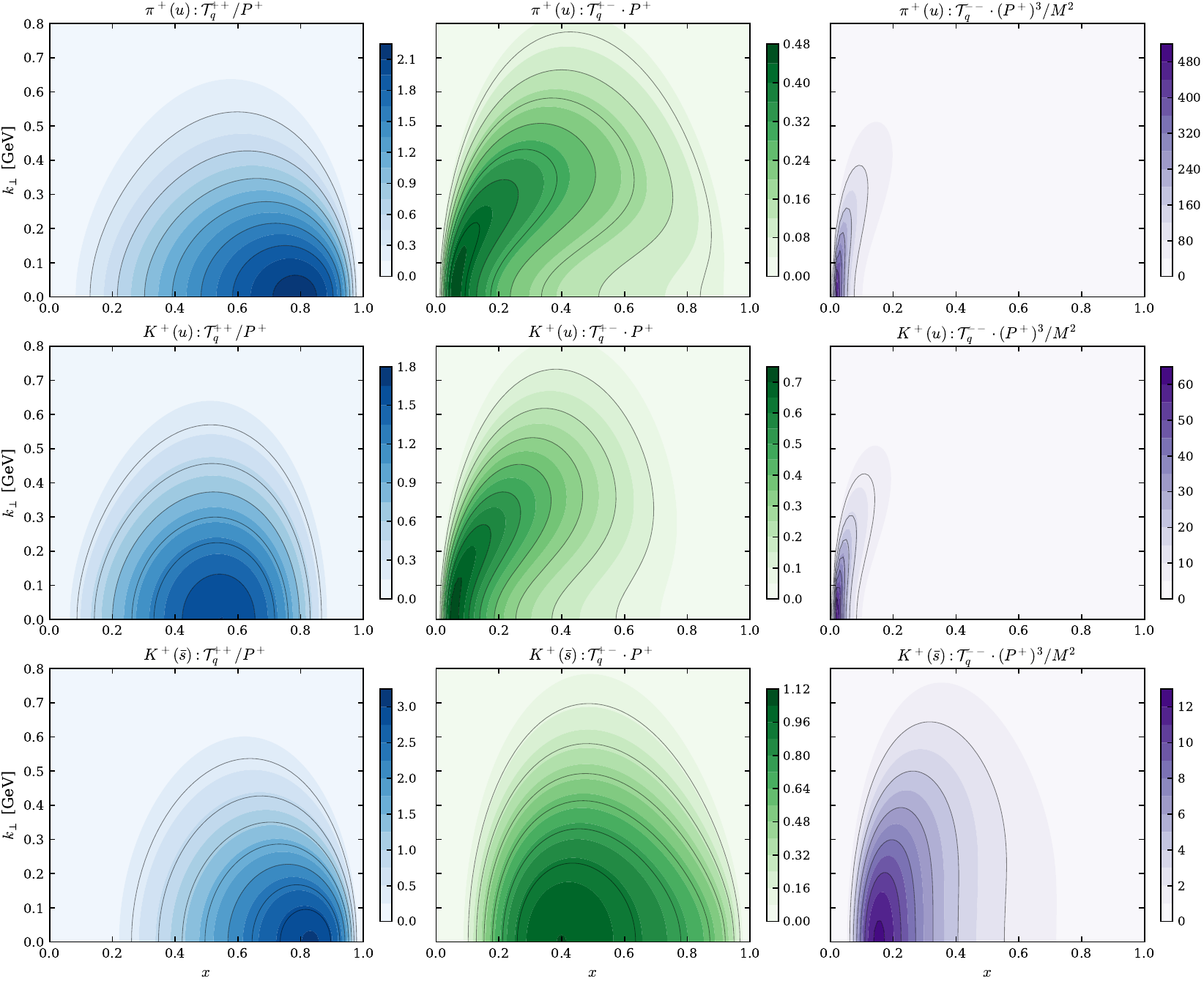}
    \caption{Two-dimensional contour distributions of the boost-invariant scaled light-front EMT components. The top, middle, and bottom rows correspond to $\pi^+(u)$, $K^+(u)$, and $K^+(\bar{s})$, while the left, middle, and right columns show $\mathcal{T}_q^{++}/P^+$, $P^+ \mathcal{T}_q^{+-}$, and $(P^+)^3 \mathcal{T}_q^{--}/M^2$, respectively.}
    \label{fig_emt_partition}
\end{figure*}

Of the nine light-front EMT components in Eq.~\eqref{eq_all_T_components}, the four vector-flux components carrying a single transverse index ($\mathcal{T}_q^{+i}$, $\mathcal{T}_q^{i+}$, $\mathcal{T}_q^{i-}$, and $\mathcal{T}_q^{-i}$) vanish upon azimuthal integration over $\bfk$, while the purely transverse block $\mathcal{T}_q^{ij}$ defines the isotropic pressure and shear stress analyzed in Sec.~\ref{subsec_results_pressure_rings}. The remaining three components, $\mathcal{T}_q^{++}$, $\mathcal{T}_q^{+-}$, and $\mathcal{T}_q^{--}$, therefore form the complete azimuthally symmetric sector governing longitudinal momentum, light-front energy, and longitudinal normal stress. Figure~\ref{fig_emt_partition} compares these three boost-invariant scaled light-front EMT components across the three constituent states. In the left column, the longitudinal momentum density $\mathcal{T}_q^{++}/P^+$ from Eq.~\eqref{eq_T_pp} exhibits smooth, single-peaked profiles tracking $x f_1$, reaching $2.18\text{ GeV}^{-2}$ at $x \approx 0.79$ for $\pi^+(u)$, $1.65\text{ GeV}^{-2}$ at $x \approx 0.55$ for $K^+(u)$, and $3.03\text{ GeV}^{-2}$ at $x \approx 0.83$ for $K^+(\bar{s})$.

In the middle column of Fig.~\ref{fig_emt_partition}, the light-front energy density $P^+ \mathcal{T}_q^{+-}$ from Eq.~\eqref{eq_T_pm} shifts toward smaller $x$ due to its $1/x$ kinematic weight. For $K^+(u)$, the energy density concentrates predominantly below $x \approx 0.20$ with a dimensionless peak of $0.72$ at $x \approx 0.06$, compared with $0.46$ at $x \approx 0.06$ for $\pi^+(u)$. By contrast, the heavier strange constituent mass $m_s$ in the numerator of Eq.~\eqref{eq_T_pm} raises $K^+(\bar{s})$ to the largest peak amplitude among the three states, reaching $1.04$ at $x \approx 0.40$ with a broader transverse-momentum spread.

In the right column of Fig.~\ref{fig_emt_partition}, the rescaled longitudinal normal stress $(P^+)^3 \mathcal{T}_q^{--}/M^2$ from Eq.~\eqref{eq_T_mm} combines an additional $1/x$ kinematic weight with the small-$x$-enhanced twist-4 distribution $f_3$, compressing the stress into a narrow low-$x$ band for the light constituents. Both $\pi^+(u)$ and $K^+(u)$ peak at $x \approx 0.02$ with dimensionless magnitudes of $483.6$ and $63.3$, respectively, where the pion amplitude is enhanced by the $1/M_\pi^2$ factor in $f_3$. Meanwhile, the heavier strange constituent shifts the $K^+(\bar{s})$ peak to $x \approx 0.15$ with a lower magnitude of $12.2$. Across Eqs.~\eqref{eq_T_pp}, \eqref{eq_T_pm}, and \eqref{eq_T_mm}, successive powers of $1/x$ systematically pull the dominant strength from large $x$ in the momentum density down toward the small-$x$ boundary in the longitudinal normal stress.

To complement the phase-space distributions with global benchmarks, Table~\ref{tab_integrated_moments} summarizes the integrated moments characterizing longitudinal momentum sharing ($\langle x \rangle$), transverse-momentum broadening ($\langle \bfk^2 \rangle$), average light-front energy ($\langle k^- \rangle / P^-$), and total transverse pressure ($\int dx\, d^2\bfk\, P^+ \sigma_q$). For $\pi^+(u)$, isospin symmetry gives $\langle x \rangle_u = 0.500$. In $K^+$, the heavier strange constituent carries a larger longitudinal momentum share, with $\langle x \rangle_{\bar{s}} = 0.578$ compared to $\langle x \rangle_u = 0.422$, summing to unity. Two-body transverse momentum conservation $\bm{k}_{\perp 1} = -\bm{k}_{\perp 2}$ enforces an identical mean-squared transverse momentum of $\langle \bfk^2 \rangle = 0.143\text{ GeV}^2$ for both $u$ and $\bar{s}$ in the kaon, compared with $\langle \bfk^2 \rangle = 0.140\text{ GeV}^2$ for $\pi^+(u)$. The integrated transverse pressure $\int dx\, d^2\bfk\, P^+ \sigma_q$ is largest for $K^+(u)$ at $0.196\text{ GeV}^2$, intermediate for $\pi^+(u)$ at $0.168\text{ GeV}^2$, and smallest for $K^+(\bar{s})$ at $0.142\text{ GeV}^2$, reflecting the low-$x$ enhancement of $f^\perp$ for the light $u$ quark. Finally, the light-front energy ratio $\langle k^- \rangle / P^-$ exceeds unity for all three states, taking values of $2.12$ for $K^+(u)$, $3.66$ for $K^+(\bar{s})$, and $22.53$ for $\pi^+(u)$. In the kaon, the heavier strange mass elevates $k^-$ despite the larger average $x$ of $\bar{s}$, whereas in the pion $P^-$ is suppressed by the small squared meson mass $M_\pi^2$. This excess arises because the on-shell constituent dispersion captures only the positive kinetic energy of the valence quarks without negative binding-interaction contributions.

\begin{table*}[t]
\caption{Integrated moments and global mechanical properties of valence quarks in the pion and kaon.}
\label{tab_integrated_moments}
\centering
\setlength{\tabcolsep}{10pt}
\renewcommand{\arraystretch}{1.2}
\begin{tabular}{lccccc}
\hline\hline
Hadron state & $\langle x \rangle$ & $\langle \bfk^2 \rangle\ [\text{GeV}^2]$ & $\langle k^- \rangle / P^-$ & $\int dx\, d^2\bfk\, P^+ \sigma_q\ [\text{GeV}^2]$ \\
\hline
$\pi^+(u)$      & 0.500 & 0.140 & 22.53 & 0.168 \\
$K^+(u)$        & 0.422 & 0.143 & 2.12  & 0.196 \\
$K^+(\bar{s})$  & 0.578 & 0.143 & 3.66  & 0.142 \\
\hline\hline
\end{tabular}
\end{table*}

\subsection{Transverse pressure distributions}
\label{subsec_results_pressure_rings}

\begin{figure*}[t]
    \centering
    \includegraphics[width=\textwidth]{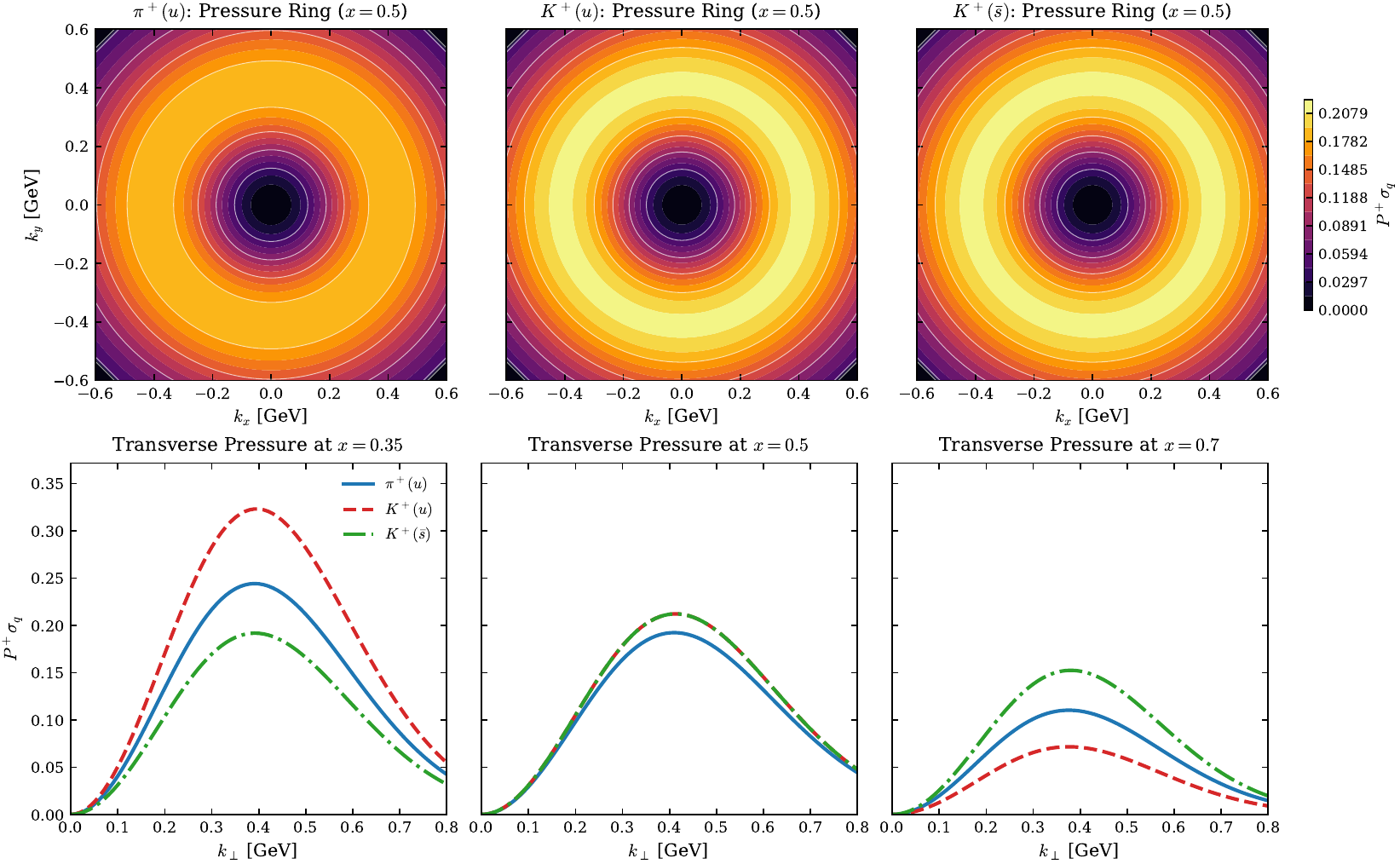}
    \caption{Momentum-space transverse pressure distributions for pseudoscalar mesons. The top row illustrates the two-dimensional scaled transverse pressure $P^+ \sigma_q(k_x, k_y)$ in the $(k_x, k_y)$ plane at fixed longitudinal fraction $x = 0.50$ across the left, middle, and right panels for $\pi^+(u)$, $K^+(u)$, and $K^+(\bar{s})$, respectively, showing the characteristic central depletion and positive pressure ring. The bottom row displays one-dimensional line cuts of $P^+ \sigma_q$ as functions of $k_\perp$ across the left, middle, and right panels at $x = 0.35$, $x = 0.50$, and $x = 0.70$, respectively. Solid blue curves denote $\pi^+(u)$, dashed red curves denote $K^+(u)$, and dash-dotted green curves denote $K^+(\bar{s})$.}
    \label{fig_mechanical_stresses}
\end{figure*}

To examine the momentum-space mechanical forces encoded in $\mathcal{T}_q^{ij}$, Fig.~\ref{fig_mechanical_stresses} displays the scaled transverse pressure $P^+ \sigma_q$ in the two-dimensional $(k_x, k_y)$ plane at the kaon symmetry point $x = 0.50$, together with one-dimensional $k_\perp$ cuts at $x = 0.35$, $0.50$, and $0.70$ bracketing the low- and large-$x$ regimes. In the top row, the transverse pressure vanishes identically at the origin $k_\perp = 0$ and forms an azimuthally symmetric ring of positive pressure. This topology arises directly from the $\bfk^2$ factor in Eq.~\eqref{eq_transverse_pressure}, which suppresses the transverse stress at zero transverse momentum even though $f^\perp$ peaks at $k_\perp = 0$, leaving a central depletion. The scaled pressure $P^+ \sigma_q$ reaches its maximum along a ring at $k_\perp \approx 0.38\text{--}0.42\text{ GeV}$ before falling off at large transverse momentum. By Eq.~\eqref{eq_transverse_pressure}, the transverse shear stress $\Pi_q = 2\sigma_q$ exhibits the identical ring profile with twice the magnitude.

The one-dimensional cuts in the bottom row illustrate how constituent flavor alters this pressure ring across longitudinal momentum slices. At $x = 0.35$ in the bottom-left panel, $K^+(u)$ dominates with a dimensionless peak of $P^+ \sigma_q \approx 0.32$, followed by $\pi^+(u)$ at $0.24$ and $K^+(\bar{s})$ at $0.19$. At $x = 0.50$ in the bottom-middle panel, the kaon exchange symmetry $f_1^{K^+(u)}(x, k_\perp) = f_1^{K^+(\bar{s})}(1-x, k_\perp)$ causes the $K^+(u)$ and $K^+(\bar{s})$ curves to coincide identically, and all three states cluster closely with peaks between $0.19$ and $0.21$, matching the top-row pressure maps. At $x = 0.70$ in the bottom-right panel, the flavor hierarchy reverses, as the heavy strange antiquark in $K^+(\bar{s})$ dominates with a peak of $0.15$, while $\pi^+(u)$ peaks near $0.11$ and $K^+(u)$ drops to $0.07$. Because the $1/x$ factor in $f^\perp$ weights the low-$x$ region more heavily than the large-$x$ region, the low-$x$ enhancement of $K^+(u)$ outweighs the large-$x$ reversal of $K^+(\bar{s})$, producing the global ordering of integrated transverse pressures reported in Table~\ref{tab_integrated_moments}.

\subsection{Stress anisotropy and isotropic boundary crossing}
\label{subsec_results_stress_anisotropy}

\begin{figure*}[t]
    \centering
    \includegraphics[width=\textwidth]{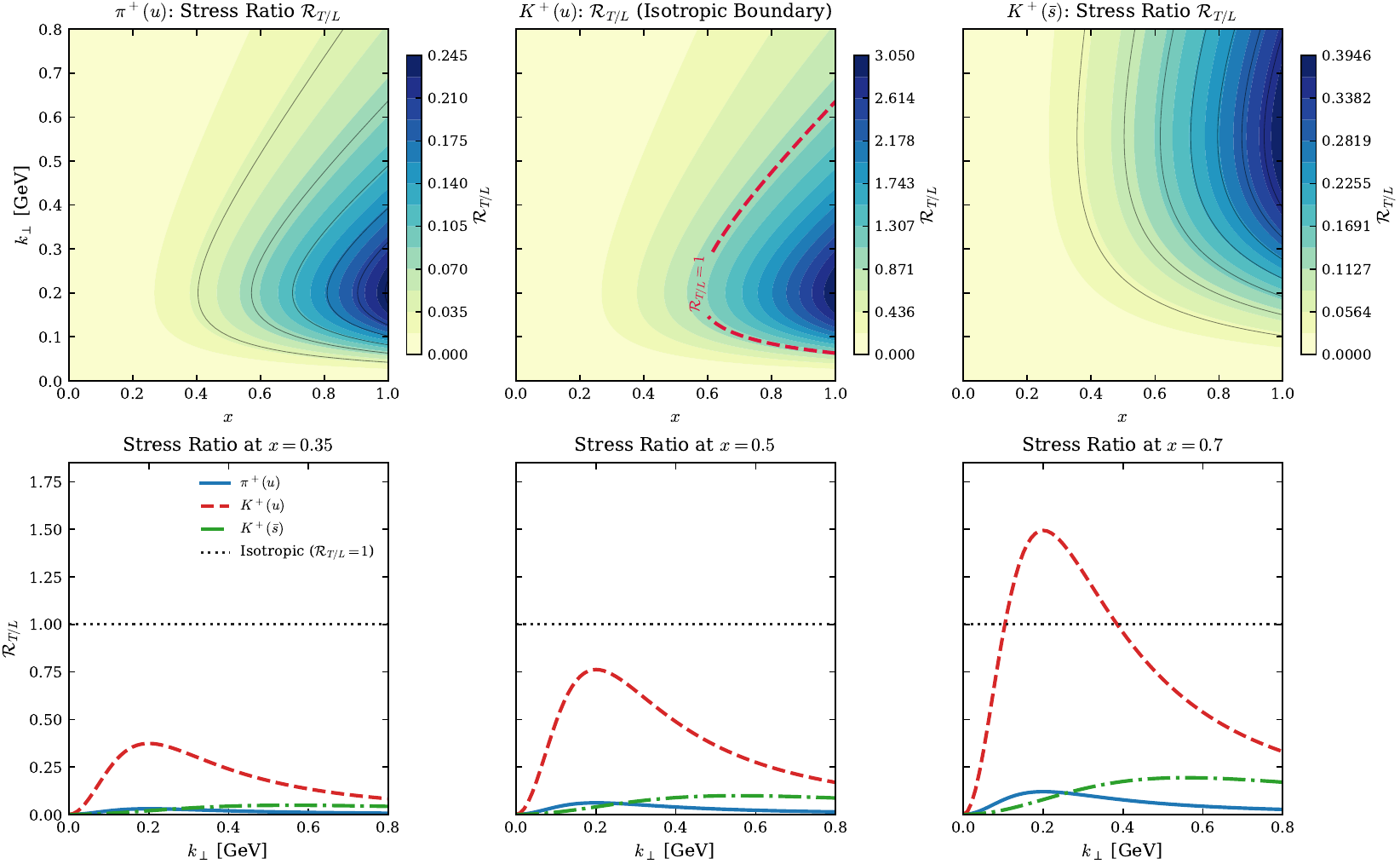}
    \caption{Transverse-to-longitudinal stress anisotropy ratio $\mathcal{R}_{T/L}(x, k_\perp)$ defined in Eq.~\eqref{eq_RTL_def}. The top row presents two-dimensional contour maps in the $(x, k_\perp)$ plane for $\pi^+(u)$, $K^+(u)$, and $K^+(\bar{s})$ across the left, middle, and right panels, respectively, where the red dashed curve in the middle panel denotes the isotropic boundary $\mathcal{R}_{T/L} = 1$. The bottom row displays one-dimensional cuts of $\mathcal{R}_{T/L}$ as functions of $k_\perp$ at $x = 0.35$, $x = 0.50$, and $x = 0.70$ across the left, middle, and right panels, respectively. Solid blue curves denote $\pi^+(u)$, dashed red curves denote $K^+(u)$, dash-dotted green curves denote $K^+(\bar{s})$, and the horizontal dotted black line indicates the isotropic threshold $\mathcal{R}_{T/L} = 1$.}
    \label{fig_stress_anisotropy_rtl}
\end{figure*}

Figure~\ref{fig_stress_anisotropy_rtl} presents the boost-invariant stress anisotropy ratio $\mathcal{R}_{T/L}$ defined in Eq.~\eqref{eq_RTL_def}. Because the momentum-space wave function cancels in Eq.~\eqref{eq_RTL_analytic}, $\mathcal{R}_{T/L}$ is governed purely by kinematics and the mass ratio $M/m_q$. In the collinear limit $k_\perp \to 0$, the ratio vanishes quadratically in $k_\perp$, reflecting the suppression of transverse pressure relative to the longitudinal normal stress. At large transverse momentum $k_\perp \gg m_q$, it decays as $2 x^2 M^2 / k_\perp^2$. Between these limits, $\mathcal{R}_{T/L}$ attains an exact maximum at $k_\perp = m_q$ with peak height $x^2 M^2 / (2 m_q^2)$.

A qualitative distinction emerges among the three constituent states. For $\pi^+(u)$, the small pion mass limits the maximum value of $\mathcal{R}_{T/L}$ to $M_\pi^2 / (2 m_u^2) \approx 0.245$ as $x \to 1$, keeping the pion strictly in the longitudinally dominated regime $\mathcal{R}_{T/L} < 1$ across its entire phase space. Similarly, for $K^+(\bar{s})$, the large strange constituent mass $m_s$ suppresses the ratio to a maximum of $M_K^2 / (2 m_s^2) \approx 0.39$ as $x \to 1$.

In contrast, the light $u$ quark in the kaon combines the larger hadron mass $M_K$ with the small constituent mass $m_u$. Once $x$ exceeds the threshold $\sqrt{2} m_u / M_K \approx 0.57$, the peak value $x^2 M_K^2 / (2 m_u^2)$ surpasses unity. As shown in the top-middle panel of Fig.~\ref{fig_stress_anisotropy_rtl}, $K^+(u)$ develops a bounded region where $\mathcal{R}_{T/L} \ge 1$, reaching values up to $M_K^2 / (2 m_u^2) \approx 3.05$ as $x \to 1$.

The line cuts in the bottom row of Fig.~\ref{fig_stress_anisotropy_rtl} display this transition directly. At $x = 0.35$ and $x = 0.50$ in the bottom-left and bottom-middle panels, all three curves remain below the isotropic threshold $\mathcal{R}_{T/L} = 1$, with $K^+(u)$ reaching $0.76$ at $x = 0.50$. At $x = 0.70$ in the bottom-right panel, $K^+(u)$ crosses the isotropic threshold, peaking at $\mathcal{R}_{T/L} \approx 1.50$ at $k_\perp = m_u$ and remaining above unity across the interval $k_\perp \in [0.10, 0.39]\text{ GeV}$. Meanwhile, $\pi^+(u)$ and $K^+(\bar{s})$ remain below $0.25$ across all $k_\perp$. This boundary crossing demonstrates how a large hadron-to-constituent mass ratio creates a localized regime of transverse stress dominance inside asymmetric mesons.
\section{Conclusion}
\label{sec_conclusion}

In this work, we have extended momentum-space EMT tomography into the spin-0 pseudoscalar meson sector through a comparative analysis of the gravitational TMDs and mechanical properties of the charged pion and kaon. Combining the model-independent matching of the longitudinal and transverse EMT columns with the on-shell constituent approach in the relativistic LFQM \cite{Lorce:2023zzg,Jebarson:2026onshell}, we resolved the unintegrated light-front minus components of the valence quark EMT. Under the condition that active constituents sit on their effective light-front mass shell, the light-front energy factorizes algebraically, allowing all ten gravitational TMDs to be determined in closed analytic form from the canonical vector TMDs up to twist-4.

This framework enabled the evaluation of all nine light-front EMT components $\mathcal{T}_q^{\mu\nu}$ and their associated mechanical observables across $\pi^+(u)$, $K^+(u)$, and $K^+(\bar{s})$. In the light-front minus sector, $SU(3)$ flavor symmetry breaking produces a nodal boundary in $a_4$ exclusively for $K^+(u)$, where the light constituent mass falls below the kaon mass, while the physical light-front energy density remains strictly positive throughout phase space. The transverse isotropic pressure $\sigma_q$ forms an azimuthally symmetric ring of positive pressure with a central depletion at zero transverse momentum. Furthermore, longitudinal momentum cuts reveal that flavor symmetry breaking shifts pressure dominance from the light $u$ quark at small $x$ to the heavy $\bar{s}$ antiquark at large $x$.

Finally, we examined the boost-invariant, wave-function-independent stress anisotropy ratio $\mathcal{R}_{T/L}$. While $\pi^+(u)$ and $K^+(\bar{s})$ remain strictly in the longitudinally dominated regime $\mathcal{R}_{T/L} < 1$ across all phase space, the light $u$ quark in the kaon crosses the isotropic threshold $\mathcal{R}_{T/L} = 1$ at large longitudinal momentum fractions, reaching values up to $3.05$. This crossover reveals a bounded, transversely dominated mechanical regime generated by the interplay between a light active quark and a heavy spectator antiquark. The present on-shell valence treatment isolates the positive kinetic energy and kinetic stress of bound quarks without explicit gluon fields or binding-interaction terms. Natural extensions therefore include incorporating higher Fock states, gluon gravitational TMDs, and dynamical quark-gluon-quark correlations, as well as generalizing the analysis to heavy pseudoscalar and vector mesons \cite{Saha:2026gluon,Brodsky:2000xy,Chang:2025lrc}.

\begin{acknowledgments}
    H.D. would like to thank the Science and Engineering Research Board, Anusandhan-National Research Foundation, Government of India under the scheme SERB-POWER Fellowship (ref.~no.~SPF/2023/000116) for financial support.
\end{acknowledgments}

\bibliography{references}

\end{document}